\documentclass[%
 aps,
 physrev,
 preprint,
 groupedaddress,
 amsmath,amssymb,
 floatfix,
 longbibliography,
]{revtex4-2}

\usepackage{graphicx}
\usepackage{dcolumn}
\usepackage{bm}

\newcommand{\panel}[2]{\begin{minipage}[t]{0.49\textwidth}\centering
  \includegraphics[width=\linewidth]{#1}\par\vspace{0.2ex}{\small #2}\end{minipage}}

\newcommand{\NtoysBand}{1000}
\newcommand{\NtoysCovER}{980}
\newcommand{\NtoysCovNR}{1000}
\newcommand{\ERmedian}{1.73\times10^{-10}}
\newcommand{\ERbandLow}{1.35}
\newcommand{\ERbandHigh}{2.19}
\newcommand{\ERcoverage}{$(96.6\pm0.6)\%$}
\newcommand{\NRmedian}{3.93\times10^{-9}}
\newcommand{\NRbandLow}{2.95}
\newcommand{\NRbandHigh}{4.88}
\newcommand{\NRcoverage}{$(95.2\pm0.7)\%$}

\begin{document}


\title{Constraints on Neutrino Magnetic Moments from a Low-Threshold Liquid-Argon Ionization Spectrum and Projections for Tonne-Scale Argon Detectors}

\author{Yiming Chen}
\affiliation{
 Institute of High Energy Physics, Chinese Academy of Sciences, Beijing 100049, China
}%
\affiliation{
 University of Chinese Academy of Sciences, Beijing 100049, China
}%
\author{Yi Wang}
 \email{Contact author: wangyi90@ihep.ac.cn}
\affiliation{
 Institute of High Energy Physics, Chinese Academy of Sciences, Beijing 100049, China
}%
\affiliation{
 University of Chinese Academy of Sciences, Beijing 100049, China
}%
\author{Yongpeng Zhang}
\affiliation{
 Institute of High Energy Physics, Chinese Academy of Sciences, Beijing 100049, China
}%
\affiliation{
 University of Chinese Academy of Sciences, Beijing 100049, China
}%

\begin{abstract}
Neutrino magnetic moments probe physics beyond the minimal extension of the Standard Model with Dirac neutrino masses, and the enhancement of magnetic scattering as $1/T$, where $T$ is the recoil energy, rewards detectors with the lowest possible thresholds.  
Ionization-only (S2-only) analyses of dual-phase liquid-argon time-projection chambers have demonstrated electron-equivalent analysis thresholds below $100~\mathrm{eV}_{ee}$; however, to our knowledge, such analyses have not previously been used to constrain neutrino magnetic moments.
We reinterpret the published DarkSide-50 S2-only spectrum ($12\,306~\mathrm{kg\,d}$, $4\leq N_e<170$ electrons, threshold about $0.06~\mathrm{keV}_{ee}$) with a binned profile likelihood built from the public spectrum and background components, and obtain a 90\% confidence-level upper limit of $2.18\times10^{-10}\,\mu_B$ on the effective magnetic moment from the electron-recoil channel; a nuclear-recoil template gives $4.15\times10^{-9}\,\mu_B$ and quantifies the sensitivity of the few-electron channel to coherent magnetic scattering.
Scans of the expected limit follow the $(B/{\cal E})^{1/4}$ dependence on background $B$ and exposure ${\cal E}$ of a background-dominated search.  
For a tonne-scale detector with the DarkSide-LowMass baseline parameters and a two-electron threshold, the expected electron-recoil limits are $1.5\times10^{-11}$ and $1.2\times10^{-11}\,\mu_B$ at $1$ and $5~\mathrm{t\,yr}$, within a factor of 1.5--2.3 of the current xenon limits, while the nuclear-recoil benchmarks lie below the constraints extracted from solar coherent-scattering data.  
Radioactive background controls the electron-recoil reach, and the few-electron ionization response controls the nuclear-recoil reach.

\end{abstract}

\maketitle

\section{Introduction}
\label{sec:introduction}

Neutrino oscillations establish that neutrinos are massive, but they do not identify the origin of neutrino mass or determine whether neutrinos are Dirac or Majorana particles \cite{PDG24}.  
Neutrino electromagnetic properties provide a complementary probe because diagonal and transition moments are sensitive to the mass structure and to new particles or symmetries beyond the Standard Model (SM) \cite{NMM1,NMM2,Bell2005,Lindner2017}.  
In the minimal extension of the SM with Dirac neutrino masses, the magnetic moment is proportional to the neutrino mass and lies far below experimental reach \cite{first}; an observable signal would therefore point to additional physics.  
Magnetic moments also affect stellar energy transport, but the resulting constraints depend on stellar-model assumptions \cite{sensitivity_astro1,sensitivity_astro2}.
Laboratory measurements provide independent tests of these properties and benefit from the enhancement of magnetic neutrino--electron scattering, whose differential cross section scales approximately with the inverse recoil energy $T$, whereas the weak cross section is nearly flat in $T$.  
Lowering the electron-recoil threshold from $1~\mathrm{keV}_{ee}$ to $0.06~\mathrm{keV}_{ee}$ therefore raises the magnetic differential cross section at threshold by a factor of about 17 without a corresponding increase of the weak signal, so the recoil threshold is a central experimental consideration alongside the target mass and the radioactive background.

Laboratory searches use both solar and reactor neutrinos \cite{Borexino,TEXONO,GEMMA}.  
Recent low-background liquid-xenon time-projection chamber (TPC) results provide direct electron-recoil (ER) benchmarks for the present study \cite{LXe1,LXe2,LXe3,LZ2026}, and their public spectra have themselves been reinterpreted in terms of neutrino electromagnetic properties \cite{LZreanalysis,LZXENONcomparison}.
The quantity constrained in a scattering experiment is generally an effective magnetic moment whose interpretation depends on the source, propagation, and flavor composition at the detector \cite{NMM1,NMM2}.
Solar neutrinos undergo flavor conversion described by the Mikheyev--Smirnov--Wolfenstein mechanism in the large-mixing-angle regime (MSW-LMA) before reaching Earth \cite{MSW1,MSW2,PDG24}.  
Flavor conversion changes the weak neutrino--electron scattering ($\nu$ES) spectrum because electron neutrinos also interact through the charged current, whereas coherent elastic neutrino--nucleus scattering (CE$\nu$NS) is approximately flavor blind for active neutrinos.  
The main analysis adopts a flavor-universal effective magnetic moment, $\mu_{\rm eff}$, for which active-flavor conversion does not change the magnetic-scattering rate.  
Oscillation probabilities are included in the weak-ER prediction.  
Flavor-specific hypotheses, in which one moment varies while the other two are fixed to zero, follow from the universal result by a simple rescaling and are quoted for comparison with short-baseline experiments.

Liquid argon offers atomic and nuclear responses complementary to those of xenon.  
Its lower nuclear mass gives a less compressed nuclear-recoil (NR) spectrum for a fixed neutrino energy, leading to a different dependence on the recoil threshold.  
In a dual-phase argon TPC, the electrons extracted into the gas are amplified by proportional electroluminescence, and DarkSide-50 has used this ionization-only (S2-only) channel with low-radioactivity underground argon to reach an analysis threshold of four electrons, or about $0.06~\mathrm{keV}_{ee}$ of electron-recoil energy \cite{DArTPC,vol1,S2PE,vol2,DS50-12tond}.  
Removing the prompt-scintillation (S1) requirement lowers the threshold, but also removes event-by-event ER/NR identification; the electron-count spectrum must instead be tested against response-folded signal and background templates.  
This low-threshold argon data set has been used to search for light dark matter \cite{DS50-12tond,DarkSideElectron2023}, but not, to our knowledge, for neutrino electromagnetic properties.  
The proposed tonne-scale DarkSide-LowMass experiment extends the same electron-counting approach with reduced radioactive backgrounds and a lower threshold \cite{GlobalArgonDarkMatter:2022ppc}.

Argon has already been used to constrain neutrino magnetic moments through CE$\nu$NS.  
Analyses of the COHERENT measurement with the single-phase CENNS-10 detector \cite{COHERENTAr2021} bound the electron- and muon-neutrino moments at the level of several $10^{-9}\,\mu_B$ \cite{Miranda2020,Cadeddu2020}, and the argon data have entered combined fits with cesium-iodide and reactor data \cite{Cadeddu2020,enhance1}.  
These analyses use nuclear recoils induced by pion-decay-at-rest neutrinos with energies of tens of MeV.  
The present work is complementary in source, channel, and threshold: it uses solar neutrinos and the ionization-only electron-count spectrum, whose sub-keV threshold gives access to the $1/T$-enhanced neutrino--electron channel that dominates the sensitivity.

Solar neutrinos produce ERs through $\nu$ES and NRs through CE$\nu$NS, and a magnetic moment contributes to both processes.  
We test two restricted signal hypotheses, $H_{\rm ER}$ and $H_{\rm NR}$, in which only the magnetic ER (MM-ER) or only the magnetic NR (MM-NR) template is varied (Sec.~\ref{sec:analysis}).  
Because the accepted MM-ER yield exceeds the accepted MM-NR yield by more than three orders of magnitude at a common moment, the $H_{\rm ER}$ result is the constraint on $\mu_{\rm eff}$, whereas the $H_{\rm NR}$ result characterizes the sensitivity of the ionization channel to a nuclear-recoil magnetic template.

This paper makes three contributions.  
First, we reinterpret the published DarkSide-50 ionization spectrum ($12\,306~\mathrm{kg\,d}$, $4\leq N_e<170$, where $N_e$ is the reconstructed electron count) with a binned profile likelihood and obtain the first constraint on neutrino magnetic moments from a liquid-argon ionization spectrum.  
Second, we use the same likelihood to quantify how the expected limit depends on threshold, exposure, and radioactive background, and show that it follows the $(B/{\cal E})^{1/4}$ scaling of a background-dominated search.  
Third, we use the published DarkSide-LowMass charge yields and background templates \cite{GlobalArgonDarkMatter:2022ppc} to project the reach of a tonne-scale low-threshold argon detector and to identify the detector conditions that control it.

\section{Theoretical framework}
\label{sec:theory}

\subsection{Neutrino--electron scattering}

For a neutrino of flavor $\ell=e,\mu,\tau$ and energy $E_\nu$ producing an electron recoil of energy $T_e$, the tree-level SM differential cross section per free electron is
\begin{widetext}
\begin{equation}
\begin{split}
\left(\frac{d\sigma_{\nu_\ell e}}{dT_e}\right)_{\rm SM}=\frac{G_F^2m_e}{2\pi}\bigg[&(g_V^\ell+g_A^\ell)^2+(g_V^\ell-g_A^\ell)^2\left(1-\frac{T_e}{E_\nu}\right)^2+\big((g_A^\ell)^2-(g_V^\ell)^2\big)
\frac{m_eT_e}{E_\nu^2}\bigg].
\end{split}
\label{eq:nues-sm}
\end{equation}
\end{widetext}
Here $G_F$ is the Fermi constant and $m_e$ is the electron mass.  
The vector and axial-vector couplings are $g_V^e=2\sin^2\theta_W+1/2$, $g_A^e=1/2$, $g_V^{\mu,\tau}=2\sin^2\theta_W-1/2$, and $g_A^{\mu,\tau}=-1/2$, where $\theta_W$ is the weak mixing angle.  
We use the low-momentum-transfer value $\sin^2\theta_W=0.23873$ in the $\overline{\rm MS}$ scheme \cite{PDG24}.  
Equation~(\ref{eq:nues-sm}) follows the standard low-energy neutrino--electron convention \cite{NMM1,NMM2}.  
Electron-neutrino scattering includes both charged- and neutral-current contributions, whereas the other active flavors scatter from electrons only through the neutral current.

A magnetic moment adds the incoherent helicity-flipping contribution \cite{NMM1,NMM2}:
\begin{equation}
\left(\frac{d\sigma_{\nu e}}{dT_e}\right)_{\rm MM}
=\frac{\pi\alpha^2}{m_e^2}
\left(\frac{1}{T_e}-\frac{1}{E_\nu}\right)
\left(\frac{\mu_{\rm eff}}{\mu_B}\right)^2,
\label{eq:nues-mm}
\end{equation}
where $\alpha$ is the fine-structure constant and $\mu_B$ is the Bohr magneton.
This magnetic contribution does not interfere with the SM amplitude.  
Its $1/T_e$ behavior drives the threshold dependence of the DarkSide ionization analysis.  
For reference, in the minimal extension of the SM with Dirac neutrino masses,
\begin{equation}
\mu_\nu^D=\frac{3eG_Fm_\nu}{8\sqrt{2}\pi^2}
\simeq3.2\times10^{-19}\,\mu_B\left(\frac{m_\nu}{\mathrm{eV}}\right),
\label{eq:dirac-mm}
\end{equation}
where $e$ is the elementary charge and $m_\nu$ is the neutrino mass.  
This prediction is many orders of magnitude below present experimental reach \cite{first,NMM1,NMM2}.

More generally, the neutrino magnetic-moment matrix may contain diagonal and transition elements in the mass basis, and because the outgoing neutrino is not observed, a scattering experiment measures an effective combination that depends on the source, propagation, and flavor composition at the detector \cite{NMM1,NMM2}.  
For the main results, we adopt a flavor-universal effective magnetic moment $\mu_{\rm eff}$ for active neutrinos, which normalizes the ER and NR magnetic-scattering templates in their respective restricted fits.

For the flavor-specific hypotheses, the incoherent flavor-diagonal parametrization is
\begin{equation}
\mu_{\rm eff}^2(E_\nu)=\sum_{\ell=e,\mu,\tau}
P_{e\ell}(E_\nu)\mu_{\nu_\ell}^2.
\label{eq:mueff}
\end{equation}
We take $P_{e\mu}(E_\nu)=[1-P_{ee}(E_\nu)]\cos^2\theta_{23}$ and $P_{e\tau}(E_\nu)=[1-P_{ee}(E_\nu)]\sin^2\theta_{23}$, with $\sin^2\theta_{23}=0.558$ for normal mass ordering \cite{PDG24}.  
Because the active-flavor probabilities sum to unity, active-flavor conversion does not change the electromagnetic rate for a flavor-universal moment.  
A solar effective moment nevertheless cannot be compared directly with a short-baseline flavor-specific bound without specifying the underlying moment assumptions.

Flavor conversion does affect the weak-ER component,
\begin{equation}
\frac{d\sigma_{\rm weak}}{dT_e}=P_{ee}(E_\nu)
\frac{d\sigma_{\nu_e e}}{dT_e}+
[1-P_{ee}(E_\nu)]\frac{d\sigma_{\nu_{\mu,\tau}e}}{dT_e}.
\label{eq:weak-osc}
\end{equation}
We approximate the MSW-LMA survival probability as $P_{ee}=0.55$ below $2~\mathrm{MeV}$ and $P_{ee}=0.31$ above $5~\mathrm{MeV}$, joined by a smooth cubic interpolation between $2$ and $5~\mathrm{MeV}$ \cite{MSW1,MSW2,PDG24}.  
The survival probability is evaluated at each neutrino energy before integration over the source spectrum.  
With the $E_\nu\leq2~\mathrm{MeV}$ cutoff used for ER in Sec.~\ref{sec:analysis}, only the low-energy branch contributes to the weak-ER prediction.  
Because $\nu_e e$ scattering contains both charged- and neutral-current contributions, flavor conversion reduces the weak-ER rate relative to an unoscillated $\nu_e$ flux.  
By contrast, CE$\nu$NS is flavor universal among the three active flavors, and its total SM rate is unchanged by active-flavor conversion.

At the low recoil energies relevant here, the target electrons are bound.
We use the stepping approximation, in which a shell contributes only when $T_e$ exceeds its binding energy \cite{Kouzakov2014,Kouzakov2011}.  
The free-electron cross sections are therefore multiplied by the number of active argon electrons,
\begin{equation}
Z_{\rm eff}(T_e)=\sum_i n_i\,\Theta(T_e-E_i^{\rm bind}),
\label{eq:zeff}
\end{equation}
where $\Theta$ is the Heaviside step function, and $n_i$ and $E_i^{\rm bind}$ are the shell occupancy and binding energy.
Using the tabulated argon shell energies \cite{zeff}, the implementation takes $Z_{\rm eff}=0,4,6,8,12,14,16,18$ as $T_e$ crosses the $M_3$, $M_2$, $M_1$, $L_3$, $L_2$, $L_1$, and $K$ binding energies at 15.7, 15.9, 29.3, 248.4, 250.6, 326.3, and $3205.9~\mathrm{eV}$.  
We apply this stepping approximation throughout the ER calculation.  
For independent electrons in hydrogen-like states it reproduces the magnetic ionization cross section to within a few percent, the largest deviation being a suppression at the ionization threshold \cite{Kouzakov2011,Kouzakov2014}.  
Electron correlations, which it neglects, suppress the cross section further near the shell thresholds in the ab initio calculations available for helium and germanium \cite{Kouzakov2014,Chen2014}, though not systematically for xenon \cite{Hsieh2019}; to our knowledge, no such calculation exists for the magnetic ionization of argon.  
The sensitivity of the DarkSide-50 result to this approximation is quantified in Sec.~\ref{sec:results}.

\subsection{Coherent nuclear scattering}

For a spin-zero nucleus of mass $m_N$, the SM CE$\nu$NS differential cross section is
\begin{equation}
\frac{d\sigma_{\rm CE\nu NS}}{dT_N}=
\frac{G_F^2m_N}{4\pi}Q_W^2F_W^2(q^2)
\left(1-\frac{T_N}{E_\nu}-\frac{m_NT_N}{2E_\nu^2}\right),
\label{eq:cevns}
\end{equation}
where $T_N$ is the nuclear-recoil energy, $Q_W=N-(1-4\sin^2\theta_W)Z$, and $q^2\simeq2m_NT_N$ \cite{Freedman1974,COHERENT2017,DresdenII2022}.  
Here, $N$ and $Z$ are the neutron and proton numbers, respectively, and $q$ is the momentum transfer.
We retain the $T_N/E_\nu$ term in the recoil calculation.  
Coherence enhances the nuclear cross section approximately as $N^2$.  
The $^8$B neutrinos provide the dominant solar contribution in the observable NR range.

Photon exchange through a neutrino magnetic moment also produces a nuclear recoil.  
For an active neutrino, neglecting the subdominant nuclear magnetic contribution, we use
\begin{equation}
\frac{d\sigma_{\nu N}^{\rm MM}}{dT_N}=
\frac{\pi\alpha^2Z^2}{m_e^2}F_{\rm ch}^2(q^2)
\left(\frac{1}{T_N}-\frac{1}{E_\nu}\right)
\left(\frac{\mu_{\rm eff}}{\mu_B}\right)^2,
\label{eq:nr-mm}
\end{equation}
following Refs.~\cite{LiXia2022,DeRomeri2025}.  
This process is also helicity flipping and does not interfere with the SM amplitude.  
The weak form factor $F_W$ primarily follows the neutron distribution, whereas $F_{\rm ch}$ follows the proton charge distribution.  As a benchmark assumption, we use the same Klein--Nystrand shape \cite{KleinNystrand1999} for both,
\begin{equation}
\begin{aligned}
F(q)&=3\frac{j_1(qR_A)}{qR_A}\frac{1}{1+q^2a_k^2},\\
R_A&=1.23A^{1/3}~\mathrm{fm},\qquad a_k=0.7~\mathrm{fm},
\end{aligned}
\label{eq:form-factor}
\end{equation}
Here, $A$ is the nuclear mass number, $j_1$ is the spherical Bessel function of the first kind and order one, and $a_k$ is the range parameter.  
This choice follows recent studies of electromagnetic neutrino interactions in CE$\nu$NS data \cite{enhance1,enhance2,DeRomeri2025}.  
The NR prediction is therefore conditional on using the common Klein--Nystrand parametrization for the weak and charge form factors.

Within the response models and analysis regions considered below, the accepted MM-NR yield is much smaller than the accepted MM-ER yield at a common $\mu_{\rm eff}$ despite the $Z^2$ coherence factor.  
The NR template is nevertheless concentrated in the first few electron bins and is therefore especially sensitive to the threshold and ionization response.

For a target of mass $m_x$, the maximum recoil energy is
\begin{equation}
T_x^{\rm max}=\frac{2E_\nu^2}{m_x+2E_\nu},
\label{eq:tmax}
\end{equation}
which makes the target dependence transparent.  
At fixed $E_\nu$, argon gives a larger maximum nuclear-recoil energy than xenon because of its smaller nuclear mass, even though the electromagnetic normalization is reduced by its smaller $Z^2$.
Together with the $1/T_N$ enhancement in Eq.~(\ref{eq:nr-mm}), this makes the accepted MM-NR rate particularly sensitive to the first few reconstructed electrons and hence to the assumed charge yield, bin migration, and analysis threshold.  
We next fold the theoretical recoil spectra with the response models adopted for DarkSide-50 and DarkSide-LowMass to determine how the recoil-level enhancement appears in the reconstructed electron multiplicity.

\section{Data and analysis}
\label{sec:analysis}

\subsection{Event rates and detector folding}

For recoil type $x=e,N$, the differential rate per unit detector mass is
\begin{equation}
\frac{dR_x}{dT_x}=\frac{N_A}{M_{\rm Ar}}
\sum_s\int_{E_\nu^{\rm min}}dE_\nu\,
\frac{d\Phi_s}{dE_\nu}\frac{d\sigma_x}{dT_x},
\label{eq:rate}
\end{equation}
where $N_A$ is the Avogadro constant and $M_{\rm Ar}=39.948\times10^{-3}~\mathrm{kg\,mol^{-1}}$ is the argon molar mass.  
We use the B16-GS98 standard-solar-model flux normalizations \cite{SolarModel1,SolarModel2} together with the standard spectral shapes of each component \cite{flux1,flux2}.  
The source list for both recoil types includes all standard solar-neutrino components: $pp$, pep, both $^7$Be lines, $^8$B, hep, and the three carbon--nitrogen--oxygen (CNO) components $^{13}$N, $^{15}$O, and $^{17}$F.  
In the ER calculation, the flux of every source is set to zero for $E_\nu>2~\mathrm{MeV}$, restricting both the weak and magnetic ER integrals to $E_\nu\leq2~\mathrm{MeV}$.  
Thus, the $^8$B and hep ER contributions contain only the portions of their spectra below this cutoff.  
Removing the cutoff changes the weak-ER and MM-ER templates and the resulting $H_{\rm ER}$ limit by less than $10^{-4}$; it is not applied to NR.  
The kinematic lower limit is
\begin{equation}
E_\nu^{\rm min}(T_x)=\frac{1}{2}\left[T_x+
\sqrt{T_x^2+2m_xT_x}\right],
\label{eq:enu-min}
\end{equation}
where $m_x=m_e$ for ER and $m_x=m_N$ for NR.  
The magnetic templates are generated at $\mu_{\rm ref}=10^{-11}\,\mu_B$ and scale with $\mu_{\rm eff}$ as $R_i^{\rm MM}(\mu_{\rm eff})=R_i^{\rm MM}(\mu_{\rm ref}) (\mu_{\rm eff}/\mu_{\rm ref})^2$.

For ER, the cross section entering Eq.~(\ref{eq:rate}) is assembled as
\begin{equation}
\frac{d\sigma_e}{dT_e}=Z_{\rm eff}(T_e)
\left(\frac{d\sigma_{\rm weak}}{dT_e}
+\frac{d\sigma_{\rm MM}}{dT_e}\right),
\label{eq:er-total-cross-section}
\end{equation}
where the weak term contains the energy-dependent survival probability in Eq.~(\ref{eq:weak-osc}).  
For NR, the corresponding sum is $d\sigma_N/dT_N=d\sigma_{\rm CE\nu NS}/dT_N+d\sigma_{\nu N}^{\rm MM}/dT_N$.

The recoil spectra are folded into bins of reconstructed electron count via
\begin{equation}
\begin{aligned}
N_i&={\cal E}\,\epsilon_{x,i}\int dT_x\,\frac{dR_x}{dT_x}\,P_{x,i}(T_x),\\
P_{x,i}(T_x)&=\int_{N_i^-}^{N_i^+}dn\,P_x(n\mid T_x),
\end{aligned}
\label{eq:folding}
\end{equation}
where $N_i$ is the expected event count, ${\cal E}$ is the exposure, $N_i^\pm$ are the edges of reconstructed-electron bin $i$, and the response $P_x(n\mid T_x)$ maps the true recoil energy to reconstructed $N_e$, including migration across bin boundaries.  
The efficiency $\epsilon_{x,i}=\epsilon_x(N_{e,i}^{\rm center})$ is applied once, after folding, and only to the neutrino templates; the digitized background components are fitted to the data and therefore already include the selection acceptance.  
The sum of $P_{x,i}$ over the selected bins can be below unity because events may fluctuate outside the region of interest, which matters most near threshold, where the steep magnetic spectra are sensitive to the charge yield and fluctuation model.

\subsection{DarkSide-50 inputs}

\begin{figure}[t]
\centering
\includegraphics[width=0.48\textwidth]{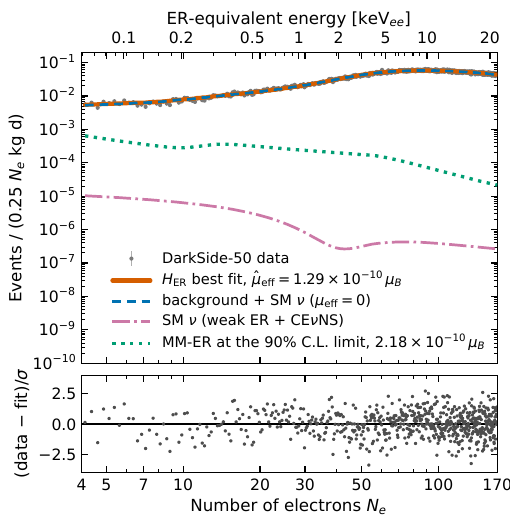}
\caption{DarkSide-50 ionization spectrum \cite{DS50-12tond} (gray points, with the published bin uncertainties), compared with the $H_{\rm ER}$ best fit of this work (solid), the background-plus-SM-neutrino expectation at $\mu_{\rm eff}=0$ with re-profiled nuisance parameters (dashed, drawn on top of the best fit, which it overlaps at this scale), the SM neutrino contribution alone, and the MM-ER template at the 90\% C.L. upper
limit.  
The lower panel shows the residuals of the best fit in units of the published bin uncertainties.  
The upper axis is the ER-equivalent energy ($\mathrm{keV}_{ee}$) from the DarkSide-50 mean ionization response and does not apply to the NR template.}
\label{fig:ds50-fit}
\end{figure}

The DarkSide-50 data set has a live time of 653.1 days and a fiducial exposure of $12\,306~\mathrm{kg\,d}=0.0337~\mathrm{t\,yr}$.  
The collaboration has not released the underlying event counts, so we digitize the published data and fitted $^{39}$Ar, $^{85}$Kr, photomultiplier-tube (PMT), and cryostat components of Fig.~7 of Ref.~\cite{DS50-12tond} in their native $0.25$-electron bins over $4\leq N_e<170$ \cite{vol1,DS50-12tond,DarkSideElectron2023}.  
The published rate integrated over each bin is multiplied by the exposure to obtain pseudo-counts.  
This conversion accounts for the bin width when the input is a rate density; it does not recover the original integer counts.  
The digitized spectrum integrates to $3.55\times10^{5}$ events over $4\leq N_e<170$, consistent with the approximately $350\,000$ events quoted for the fitted sample \cite{DS50-12tond}.  
The digitized data and background components are shown in Fig.~\ref{fig:ds50-fit}.

In the detector-response parametrizations below, $E_{\rm er}\equiv T_e$ and $E_{\rm nr}\equiv T_N$ denote the true electron- and nuclear-recoil energies, respectively.  
The numerical coefficients use $E_{\rm er}$ expressed in $\mathrm{keV}_{ee}$, $E_{\rm nr}$ expressed in $\mathrm{keV}_{nr}$, and the drift field $E_d$ expressed in $\mathrm{V/cm}$.

For ERs, the mean electron count is described by the Thomas--Imel response fitted to DarkSide-50 calibration data \cite{ThomasImel,vol2},
\begin{align}
\overline N_e^{\rm ER}&=1+E_{\rm er}\,Q_y^{\rm ER}(E_{\rm er}),\notag\\
Q_y^{\rm ER}&=\left(\frac{1}{\gamma}+p_0E_{\rm er}^{p_1}\right)\frac{\ln(1+\gamma\rho E_{\rm er})}{E_{\rm er}},
\label{eq:ds50-er-response}
\end{align}
where $\gamma=C_{\rm box}/E_d$.  
We use $E_d=200~\mathrm{V/cm}$, $C_{\rm box}=9.2~\mathrm{V/cm}$, $\rho=54.4~\mathrm{keV}_{ee}^{-1}$, $p_0=0.11$, and $p_1=1.71$, as reported in Ref.~\cite{vol2}.  
The primary recoiling electron is included through the first term in Eq.~(\ref{eq:ds50-er-response}).

The NR charge yield is described by a Bezrukov-type model \cite{Bezrukov2011}, with parameters constrained by DarkSide-50, ARIS, and SCENE calibration data \cite{vol2,ARIS2018,SCENE2015}:
\begin{align}
\epsilon&=0.0135E_{\rm nr},\qquad
s_e=0.133\frac{Z^{2/3}}{\sqrt A}\sqrt\epsilon,\qquad
x=0.953\epsilon,\notag\\
d_n&=x+0.01321x^{0.21226}+0.19593\sqrt{x},\qquad
s_n=\frac{\ln(1+1.1383x)}{2d_n},\notag\\
N_{\rm ion}&=6.8\times10^3\epsilon\frac{s_e}{s_e+s_n},\qquad
\overline N_e^{\rm NR}=\frac{\ln(1+\gamma_NN_{\rm ion})}{\gamma_N},
\label{eq:ds50-nr-response}
\end{align}
with $\gamma_N=8.1/200$.  
The stopping-power and recombination parameters are taken from Refs.~\cite{Lindhard1963,vol2}.

For both recoil types, the reconstructed-electron response is approximated by a Gaussian with
\begin{equation}
\sigma_{N_e}=\sqrt{F_{\rm ano}+r^2}\,\sqrt{\overline N_e}\simeq0.416\sqrt{\overline N_e},
\label{eq:ne-resolution}
\end{equation}
which adds in quadrature the Fano fluctuation of the ionization yield, $F_{\rm ano}=0.10$, and the relative resolution of the single-electron S2 response, $r=0.27$, both taken from the DarkSide-50 calibration \cite{vol2}.  
This parametrization describes the reconstructed $N_e$ response rather than a recoil-energy resolution.  
The probability for each quarter-electron bin is
\begin{equation}
P_{x,i}(T_x)=\Phi\!\left(\frac{N_i^+-\overline N_e^x(T_x)}{\sigma_{N_e}}\right)-\Phi\!\left(\frac{N_i^--\overline N_e^x(T_x)}{\sigma_{N_e}}\right),
\label{eq:ds50-bin-response}
\end{equation}
where $\Phi$ is the standard-normal cumulative distribution.  
Although the physical charge production is discrete, the adopted DarkSide-50 response model integrates this continuous parametrization over the published quarter-electron bin boundaries.  
The published input spectrum is already given as event rate versus $N_e$, so no conversion from photoelectrons (PE) to $N_e$ is performed in this analysis.

The $12\,306~\mathrm{kg\,d}$ exposure already incorporates the fiducial volume and the spurious-electron veto \cite{DS50-12tond}.  
The remaining quality and selection cuts are described in Ref.~\cite{DS50-12tond} as an overall acceptance that varies from $38\%$ at $N_e=4$ to $40\%$ at $N_e=15$, including the $41.9\%$ fiducial fraction; we therefore apply a selection efficiency rising linearly from $0.907$ at $N_e\leq4$ to $0.955$ at $N_e\geq15$ and constant beyond, evaluated once at the bin center after folding.

The four background normalizations have uncertainty coefficients of 14.0\%, 4.7\%, 11.5\%, and 6.6\%, respectively \cite{DS50-12tond}, implemented through the log-normal scale factors defined below.  
A single common fiducial-volume nuisance has a relative response coefficient of 1.5\% for all neutrino components and the internal $^{39}$Ar and $^{85}$Kr backgrounds, and 1.1\% for the external PMT and cryostat backgrounds (Table~II of Ref.~\cite{DS50-12tond}).  
The collaboration fit also varies the $^{39}$Ar and $^{85}$Kr spectral shapes ($Q$ values and atomic exchange/screening corrections) and the ER and NR ionization-response shapes.  
Because the public data do not provide the complete experimental likelihood, bin-to-bin covariance matrix, or these shape variations, we include the reported normalization uncertainties but hold the published background shapes fixed; Sec.~\ref{sec:results} quantifies the effect of approximate versions of these shape variations.

\subsection{DarkSide-LowMass benchmark}

DarkSide-LowMass is treated separately as a projection for a future detector, using the baseline design parameters, response models, and background templates of Ref.~\cite{GlobalArgonDarkMatter:2022ppc} as working assumptions, rather than DarkSide-50 data.  
The design of the experiment is still evolving, and the projection should be read as a benchmark for the stated assumptions.  
The projected analysis interval is $2\leq N_e<50$ in reconstructed electron count, with a default exposure of $1~\mathrm{t\,yr}$ and an extended $5~\mathrm{t\,yr}$ scenario.  
The mean ER electron count follows the Thomas--Imel form \cite{ThomasImel,GlobalArgonDarkMatter:2022ppc},
\begin{equation}
\overline N_e^{\rm ER}=1+\frac{E_d^{0.61}}{1.09}\ln\left(1+\frac{1.09\times53E_{\rm er}}{E_d^{0.61}}\right).
\label{eq:dslm-er-response}
\end{equation}
Here and below $E_d=200~\mathrm{V/cm}$.  
For NR, the conservative stopping-power model is
\begin{equation}
\overline N_e^{\rm NR}=\frac{E_d^{0.61}}{1.02}\ln\left(1+\frac{1.02\times10^4\times0.69\,\epsilon f_e}
{E_d^{0.61}}\right),
\label{eq:dslm-nr-response}
\end{equation}
where $\epsilon$ and the electronic stopping fraction $f_e$ are evaluated at $E_{\rm nr}$ using the Lindhard--Bezrukov treatment for low-energy argon recoils \cite{Lindhard1963,Bezrukov2011,vol2,ARIS2018,SCENE2015}.  
The primary ER electron is included in the mean through the first term in Eq.~(\ref{eq:dslm-er-response}).

Unlike the Gaussian parametrization adopted for DarkSide-50, the DarkSide-LowMass response is modeled at the level of discrete quanta, following Ref.~\cite{GlobalArgonDarkMatter:2022ppc}.  
For NRs, the number of ionization electrons is drawn from a binomial distribution with $E_{\rm nr}/W$ trials and success probability $\overline N_e^{\rm NR}W/E_{\rm nr}$, where $W=19.5~\mathrm{eV}$ is the average energy per excitation or ionization quantum in liquid argon, $W_{\rm ph}({\rm max})$ of Ref.~\cite{Doke2002}.  For ERs, the binomial fluctuation of the secondary electrons is suppressed such that its variance is approximately $F_{\rm ano}\overline N_e$, with the same Fano factor as in Eq.~(\ref{eq:ne-resolution}).  
The number of S2 photoelectrons is then drawn from a Poisson distribution with mean $g_2N_e$, where $g_2=75~\mathrm{PE}/e^-$ is the product of the assumed S2 photon yield of $280$ photons per electron and a photon detection efficiency of $0.27$ \cite{GlobalArgonDarkMatter:2022ppc}.  
The reconstructed electron count is the photoelectron count divided by $g_2$, and the analysis bins are the unit intervals $[n,n+1)$ of this quantity, as in the published background histograms.  
The two-electron threshold is therefore a reconstructed-electron threshold.  
The bin-center efficiency is applied as in Eq.~(\ref{eq:folding}).  
Because the accepted NR signal is concentrated in the first few electron bins, the resulting magnetic-moment benchmark depends directly on this response model.

The $^{39}$Ar, detector-gamma, and CE$\nu$NS electron-multiplicity templates are digitized from Fig.~5 of Ref.~\cite{GlobalArgonDarkMatter:2022ppc}.
These inputs are already expressed as event rate versus reconstructed $N_e$ in unit bins and are used directly, without repeating the recoil-energy response folding.  
The digitized CE$\nu$NS shape is used as the SM template in the DarkSide-LowMass likelihood, and its normalization shares the corresponding solar-source flux nuisance with the weak-ER and magnetic templates.  
We use $^{39}$Ar activities of 73 and $7.3~\mu\mathrm{Bq/kg}$, the two scenarios considered in Ref.~\cite{GlobalArgonDarkMatter:2022ppc}.  
The normalization-uncertainty coefficients are taken as 15\% for $^{39}$Ar and 10\% for the gamma component, approximating the corresponding DarkSide-50 values \cite{DS50-12tond}.  
The projection assumes complete $^{85}$Kr removal, unit efficiency over the analysis region, and no spurious-electron background.  
Charge-yield, gain, acceptance, and response-shape uncertainties are not included.  
The quoted Asimov benchmarks are therefore conditional on these detector assumptions.

\subsection{Statistical method}

Both restricted-hypothesis fits retain the weak-ER and SM CE$\nu$NS components.  
Under $H_{\rm ER}$, only the MM-ER template is scaled; under $H_{\rm NR}$, only the MM-NR template is scaled.
Each restricted-template likelihood yields an upper limit without including the alternate magnetic template, as in the CE$\nu$NS-only and electron-scattering analyses of Refs.~\cite{enhance1,DeRomeri2025,CONUS2026}.  
Because the two hypotheses are applied to the same S2-only data, their results are not independent and are not combined.  
Neither hypothesis is nested within the other, although each reduces to the background-plus-SM model at zero signal strength; we therefore do not compare $H_{\rm ER}$ and $H_{\rm NR}$ through a likelihood-ratio test.

The expected counts in bin $i$ are
\begin{equation}
\begin{split}
\nu_i(\eta_\mu,\boldsymbol\theta)&={\cal E}f_{\rm FV}\sum_s f_s \big[R_{s,i}^{\rm weak\ ER}+R_{s,i}^{\rm CE\nu NS} +\eta_\mu R_{s,i}^{\rm MM}\big]\\
&\quad+{\cal E}\sum_k b_k f_{{\rm FV},k}B_{k,i},\qquad
\eta_\mu=\left(\frac{\mu_{\rm eff}}{10^{-11}\,\mu_B}\right)^2,
\end{split}
\label{eq:model}
\end{equation}
where all $R_{s,i}$ and $B_{k,i}$ are rates integrated over reconstructed $N_e$ bin $i$.  
The magnetic template $R_{s,i}^{\rm MM}$ is selected by $H_{\rm ER}$ or $H_{\rm NR}$ and evaluated at the reference moment; $\eta_\mu$ scales only that restricted template.  In the likelihood model, $f_s=\exp(\sigma_s\theta_s)$ and $b_k=\exp(\sigma_k\theta_k)$ are log-normal flux and background scale factors, with standard-normal nuisance parameters $\theta_s$ and $\theta_k$.  
Thus, the quoted coefficients $\sigma_s$ and $\sigma_k$ specify widths in log normalization rather than exact fractional standard deviations of the scale factors.  
For DarkSide-50, $f_{\rm FV}$ and all $f_{{\rm FV},k}$ are controlled by the same standardized nuisance parameter $\theta_{\rm FV}$, with relative response coefficients of 0.015 for every neutrino component and the $^{39}$Ar and $^{85}$Kr backgrounds, and 0.011 for the PMT and cryostat backgrounds; the fiducial-volume variations are thus correlated across these components.
The solar-flux uncertainty coefficients $\sigma_s$ are 0.6\% for $pp$, 6\% for $^7$Be, 1\% for pep, 30\% for hep, 15\% for $^{13}$N, 17\% for $^{15}$O, 20\% for $^{17}$F, and 12\% for $^8$B \cite{SolarModel2}.
The two $^7$Be line templates share a single flux-normalization parameter, and the normalizations of distinct solar-neutrino components are treated as independent.

We use
\begin{equation}
{\cal L}(\eta_\mu,\boldsymbol\theta)=\prod_i\mathrm{Pois}(n_i\mid\nu_i)\prod_j\exp(-\theta_j^2/2),
\label{eq:likelihood}
\end{equation}
and profile the nuisance parameters with $\eta_\mu\geq0$.  
Upper limits are defined by the profile-likelihood-ratio crossing $q(\eta_\mu)=-2\ln\lambda(\eta_\mu)=2.71$ above the best fit, the one-parameter convention used in Refs.~\cite{enhance1,DeRomeri2025} and nominally corresponding to 90\% confidence level (C.L.) \cite{Wilks,likelihood1}.  
Because the best fit may lie at the physical boundary $\eta_\mu=0$ and the DarkSide-50 input consists of pseudo-counts, the coverage of this construction is checked with toy Monte Carlo in Sec.~\ref{sec:results}, and the results of alternative constructions (integer-electron rebinning, a Pearson $\chi^2$ objective, and the asymptotic CL$_s$ method \cite{likelihood1}) are reported for comparison.

For the DarkSide-50 fit, $n_i$ is reconstructed from the rate spectrum.  
We evaluate the Poisson-form likelihood on these generally noninteger pseudo-counts, without access to the original count covariance.
The threshold, exposure, and background scans for DarkSide-50, as well as all DarkSide-LowMass projections, instead use background-plus-SM Asimov data with $\eta_\mu=0$ \cite{likelihood1}.  
These scans and projections yield expected limits rather than observed limits.

For the DarkSide-50 ER fit, we also examine post-fit nuisance parameters.  
The pull is $\widehat\theta_j$ because the Gaussian priors have unit width, and the constraint is the post-fit standard deviation divided by the prior standard deviation.  
To estimate the impact of nuisance parameter $j$, we fix it at $\widehat\theta_j\pm\sigma_{j,{\rm post}}$ and reprofile all other parameters.
We then recalculate the upper limit.
Correlations are obtained from the covariance matrix at the global best fit.
These quantities are internal diagnostics of the restricted DarkSide-50 $H_{\rm ER}$ model; corresponding post-fit quantities are not reported for the DarkSide-LowMass projection.

\section{Results and discussion}
\label{sec:results}

\subsection{Analysis based on the DarkSide-50 results}

\subsubsection{Restricted-hypothesis limits}

Fits to the published $12\,306~\mathrm{kg\,d}$ spectrum under the two restricted hypotheses give the 90\% C.L. upper limits
\begin{equation}
\mu_{\rm eff}^{(H_{\rm ER})}<2.18\times10^{-10}\,\mu_B,
\qquad
\mu_{\rm eff}^{(H_{\rm NR})}<4.15\times10^{-9}\,\mu_B.
\label{eq:ds50-limits}
\end{equation}
Under $H_{\rm ER}$ the best fit is $\widehat\mu_{\rm eff}=1.29\times10^{-10}\,\mu_B$, corresponding to $349$ magnetic events on top of $3.55\times10^{5}$ background events; the profile-likelihood ratio between this best fit and $\mu_{\rm eff}=0$ is $q_0=0.80$, or a local significance of $0.9\sigma$, so the data are consistent with the absence of a magnetic signal and the upper limit is quoted relative to the global minimum.  
Under $H_{\rm NR}$ the best fit is $\widehat\mu_{\rm eff}=1.5\times10^{-9}\,\mu_B$ with $q_0=0.07$ ($0.3\sigma$).  
Figure~\ref{fig:ds50-fit} shows the published spectrum together with the $H_{\rm ER}$ best fit, the background-plus-SM expectation, and the MM-ER template at the upper limit; the ratio of the magnetic template to the background is largest at low $N_e$, where the $^{39}$Ar and PMT backgrounds are smallest, and the threshold scans below show that removing the bins between $N_e=4$ and $N_e=10$ weakens the expected limit by about 20\%.

\begin{figure*}[t]
\centering
\panel{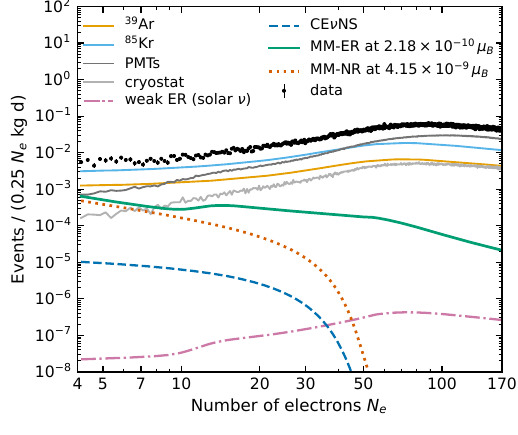}{(a) DarkSide-50 ($12\,306~\mathrm{kg\,d}$)}\hfill
\panel{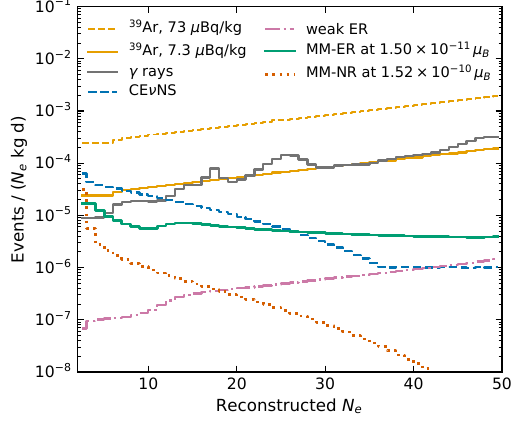}{(b) DarkSide-LowMass ($1~\mathrm{t\,yr}$)}
\caption{Signal and background templates in reconstructed-electron space.
(a) DarkSide-50 data, the four digitized background components, the weak-ER and CE$\nu$NS templates, and the MM-ER and MM-NR templates at their respective 90\% C.L. upper limits.  
(b) DarkSide-LowMass benchmark templates in unit bins of reconstructed $N_e$, with the two $^{39}$Ar scenarios and the magnetic templates at the $1~\mathrm{t\,yr}$, low-$^{39}$Ar expected limits of Table~\ref{tab:dslm-benchmarks}.}
\label{fig:templates}
\end{figure*}

The expected weak-ER and CE$\nu$NS yields are 2.40 and 5.39 events. At $\mu_{\rm ref}=10^{-11}\,\mu_B$, the accepted magnetic yields over $4\leq N_e<170$ are 2.09 MM-ER events and $8.5\times10^{-4}$ MM-NR events, or
\begin{equation}
\frac{N_{\rm MM,NR}}{N_{\rm MM,ER}}=4.1\times10^{-4}.
\label{eq:ds50-mm-yield-ratio}
\end{equation}
Thus, at a common moment the accepted magnetic yield is ER-dominated, and the $H_{\rm ER}$ result is the constraint on $\mu_{\rm eff}$ from this data set.  
The $H_{\rm NR}$ limit is not an independent bound on a universal moment: at $\mu_{\rm eff}=4\times10^{-9}\,\mu_B$ the ER channel alone would contribute about $3\times10^{5}$ events, comparable to the entire observed spectrum.  
It instead quantifies the sensitivity of the ionization channel to a nuclear-recoil magnetic template and its dependence on the threshold and NR ionization response, which is the quantity relevant for the comparison with CE$\nu$NS-based extractions in Sec.~\ref{sec:comparison}.
Figure~\ref{fig:templates} shows the corresponding signal and background templates in reconstructed-electron space for both detectors.

Because the original counts, bin covariance, and shape nuisance parameters are not public (Sec.~\ref{sec:analysis}), the goodness of fit is assessed with the published bin uncertainties: the $\chi^2$ at the best fit is $727$ for $650$ degrees of freedom ($p=0.02$), whereas treating the pseudo-counts as Poisson gives a deviance of $904$, so the published uncertainties are somewhat larger than pure Poisson fluctuations.  
The excess of $\chi^2$ over the number of bins arises at $N_e\geq50$: the 184 bins with $4\leq N_e<50$, which contain 61\% of the accepted MM-ER yield, contribute $\chi^2=188$, and the 480 bins above contribute 538.  
Multiplying the threshold $q=2.71$ by the $\chi^2$ per degree of freedom, 1.12, weakens the limit by 2\%; the corresponding factor for the Poisson deviance, 1.39, weakens it by 6\%.  
The mild residual excess is not absorbed by a background shape freedom: refitting with an unconstrained linear tilt of one background template at a time improves the $\chi^2$ by less than one unit in every case and changes the $H_{\rm ER}$ limit by $+0.1\%$ ($^{39}$Ar), $+0.5\%$ ($^{85}$Kr), $+10\%$ (PMT), and $+9\%$ (cryostat); a common tilt of the two internal templates is degenerate and is not used.  
The limit is therefore stable at the 10\% level against linear shape distortions of the public background model.

The shape uncertainties of the collaboration's background model are not linear tilts.  
They describe the atomic exchange and screening corrections to the $^{39}$Ar and $^{85}$Kr $\beta$ spectra and the ionization response, and both are largest at the lowest electron counts \cite{DS50-12tond}, where the ratio of the magnetic template to the background is largest.  
The published components are post-fit spectra and therefore contain the best-fit values of these nuisance parameters; what the fixed-shape fit omits is their residual freedom, which we approximate in two ways (Table~\ref{tab:ds50-shapes}).  
For exchange and screening we adopt the published prescription, a relative uncertainty decreasing linearly from 25\% at zero energy to zero at $200~\mathrm{eV}$ \cite{DS50-12tond}, fold it with the ER response, and assign one Gaussian-constrained nuisance parameter to each isotope.  
For the ionization response, whose post-fit uncertainty is not public, we introduce an unconstrained distortion of the ER charge yield, $N_e-1\to(N_e-1)[1+\kappa\,h(E_{\rm er})]$, applied coherently to the four background templates and to the weak-ER and MM-ER templates, with $h=1$ below $179~\mathrm{eV}$, the lowest ER calibration energy, decreasing linearly in $\ln E_{\rm er}$ to zero at $1.7~\mathrm{keV}$, the lower edge of the $^{39}$Ar calibration sample \cite{vol2}.  
The exchange and screening parameters weaken the $H_{\rm ER}$ limit by 8\% and the expected limit by 16\%.  
The response distortion weakens them by 23\% and 8\%; the fit prefers $\kappa=(1.5\pm0.9)\%$ and a larger signal, $q_0=2.5$, with a $\chi^2$ lower by two units.  
With all three parameters the limit is $2.78\times10^{-10}\,\mu_B$, 27\% above the reference, and the expected limit is 22\% weaker.  
The response test depends on the assumed form of $h$: moving its end point to $1~\mathrm{keV}$ or to the K edge, or its plateau to 100 or $300~\mathrm{eV}$, gives observed limits between 26\% below and 33\% above the reference and expected limits 4\% to 10\% above it.  
Percent-level distortions of the response thus move the observed limit by up to about 30\% in either direction, mainly through the fitted signal strength, while the expected sensitivity degrades by about 20\% when both effects are profiled.  
For the NR template the observed limit weakens by 5\%, 22\%, and 29\% in the three cases of Table~\ref{tab:ds50-shapes}, and the expected limit by up to 49\%, because the MM-NR template is confined to the lowest bins.  
The uncertainties of the $\beta$-decay $Q$ values, 1\% and 0.4\%, have a much smaller effect on the spectra \cite{DS50-12tond} and are not varied.  
We retain the fixed-shape result of Eq.~(\ref{eq:ds50-limits}) as the reference, to which the statistical checks below refer, and regard these variations as its background-shape uncertainty; removing it requires the shape nuisance parameters of the collaboration likelihood.  
The pull, impact, and correlation results below are used only as internal diagnostics of the restricted DarkSide-50 ER fit.

\begin{table}[htbp]
\caption{DarkSide-50 90\% C.L. upper limits with approximate background-shape nuisance parameters profiled.  
Observed (obs.) and expected (exp., background-plus-SM Asimov) limits are given for the two restricted templates.  
The first row is the reference fit of Eq.~(\ref{eq:ds50-limits}), in which the published shapes are held fixed.}
\label{tab:ds50-shapes}
\begin{ruledtabular}
\begin{tabular}{lcccc}
 & \multicolumn{2}{c}{$H_{\rm ER}$ [$10^{-10}\,\mu_B$]} & \multicolumn{2}{c}{$H_{\rm NR}$ [$10^{-9}\,\mu_B$]}\\
Shape freedom & obs. & exp. & obs. & exp.\\
\colrule
None (reference) & 2.18 & 1.76 & 4.15 & 3.86\\
Exchange and screening & 2.37 & 2.05 & 4.36 & 5.37\\
Low-energy ionization response & 2.68 & 1.91 & 5.07 & 4.24\\
Both & 2.78 & 2.14 & 5.35 & 5.76\\
\end{tabular}
\end{ruledtabular}
\end{table}

Table~\ref{tab:ds50-constructions} compares the reference result with three alternative constructions.  
The spread is $-5\%$ to $+7\%$ for $H_{\rm ER}$ and $-2\%$ to $+9\%$ for $H_{\rm NR}$; the asymptotic CL$_s$ limit is slightly stronger than the reference because the $q=2.71$ crossing is a two-sided convention.  
The coverage of the reference construction was checked with toy Monte Carlo.  
For each hypothesis, \NtoysBand{} pseudo-data sets were generated from the background-plus-SM expectation with the nuisance parameters at their nominal values, and \NtoysCovER{} ($H_{\rm ER}$) and \NtoysCovNR{} ($H_{\rm NR}$) further sets were generated with a magnetic signal injected at the observed upper limit.  
The expected limits from the background-only sets have medians of $\ERmedian\,\mu_B$ ($H_{\rm ER}$) and $\NRmedian\,\mu_B$ ($H_{\rm NR}$), with central 68\% intervals of $[\ERbandLow,\ERbandHigh]\times10^{-10}\,\mu_B$ and $[\NRbandLow,\NRbandHigh]\times10^{-9}\,\mu_B$.  
The observed $H_{\rm NR}$ limit lies close to its median, whereas the observed $H_{\rm ER}$ limit lies at the upper edge of its interval, consistent with the positive best-fit signal strength.  
In the injected-signal sets, the true signal strength lies below the $q=2.71$ upper crossing in \ERcoverage{} ($H_{\rm ER}$) and \NRcoverage{} ($H_{\rm NR}$) of the trials, compared with the nominal 90\%; the construction therefore over-covers, as expected for the two-sided convention, and the quoted limits are conservative in this sense.
These toys do not include nuisance-parameter fluctuations or background-shape variations.

\begin{table}[htbp]
\caption{DarkSide-50 upper limits from alternative statistical constructions applied to the same public spectrum.  
The first row is the reference result of Eq.~(\ref{eq:ds50-limits}).  
The integer-electron rebinning sums four native bins; the Pearson construction replaces the Poisson likelihood by one half of the Pearson $\chi^2$; the CL$_s$ construction uses the asymptotic one-sided test statistic \cite{likelihood1} with the same nuisance model.}
\label{tab:ds50-constructions}
\begin{ruledtabular}
\begin{tabular}{lcc}
Construction & $H_{\rm ER}$ [$10^{-10}\,\mu_B$] & $H_{\rm NR}$ [$10^{-9}\,\mu_B$]\\
\colrule
Profile likelihood, $q=2.71$ & 2.18 & 4.15\\
Same, integer-electron bins & 2.23 & 4.19\\
Pearson $\chi^2$, $\Delta\chi^2=2.71$ & 2.33 & 4.51\\
Asymptotic CL$_s$, 90\% & 2.07 & 4.05\\
\end{tabular}
\end{ruledtabular}
\end{table}

We also quote one-at-a-time flavor-specific limits in the restricted $H_{\rm ER}$ model, in which one flavor moment varies while the other two are fixed to zero.  
For the low-energy solar sample considered here the flavor weights of Eq.~(\ref{eq:mueff}) are constant, so these limits are exact rescalings of the universal result by $P_{e\ell}^{-1/2}$: $\mu_{\nu_e}<2.94\times10^{-10}\,\mu_B$, $\mu_{\nu_\mu}<4.89\times10^{-10}\,\mu_B$, and $\mu_{\nu_\tau}<4.35\times10^{-10}\,\mu_B$, using $P_{ee}=0.55$ and $\sin^2\theta_{23}=0.558$.  
These are separate one-dimensional results, not a simultaneous three-parameter fit; the universal effective moment remains the reference result.

\begin{figure*}[htbp]
\centering
\includegraphics[width=0.76\textwidth]{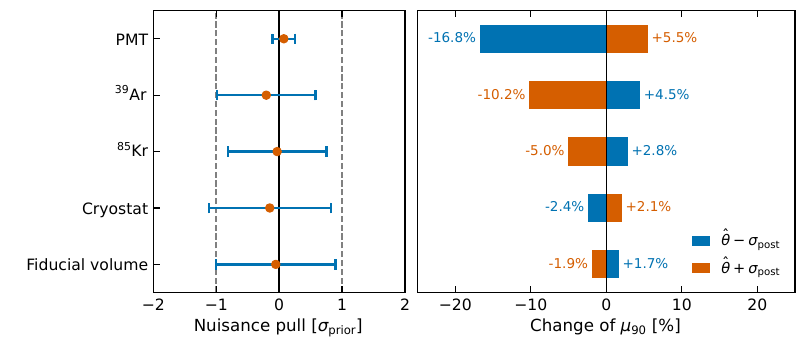}
\caption{Nuisance pull, constraint, and impact diagnostics for the restricted DarkSide-50 $H_{\rm ER}$ fit. 
Orange points show the post-fit pulls, and the horizontal intervals show the post-fit constraints relative to the unit-width priors. 
Blue (orange) bars show the fractional change in the 90\% C.L. upper limit when the indicated nuisance parameter is fixed at $\widehat\theta-\sigma_{\rm post}$ ($\widehat\theta+\sigma_{\rm post}$) and all other parameters are reprofiled.}
\label{fig:ds50-pulls}
\end{figure*}

\begin{figure}[htbp]
\centering
\includegraphics[width=0.48\textwidth]{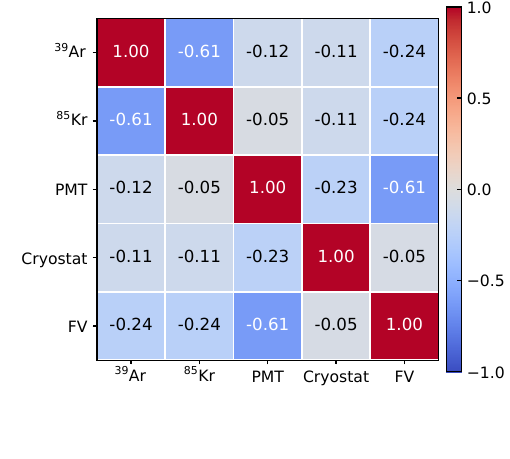}
\caption{Post-fit correlation matrix for the background and fiducial-volume (FV) nuisance parameters in the restricted DarkSide-50 $H_{\rm ER}$ fit. 
Only the background and fiducial-volume submatrix is shown; the signal strength and solar-flux nuisance parameters are not shown. Detector-response uncertainties are not varied in the fit.}
\label{fig:ds50-correlation}
\end{figure}

Figures~\ref{fig:ds50-pulls} and \ref{fig:ds50-correlation} summarize the pull--impact diagnostics and the correlation matrix, respectively.  
All post-fit pulls are below $0.25\sigma$.  
Because the nuisance impacts are correlated, they should not be interpreted as independent contributions.  
The largest anticorrelations occur between the $^{39}$Ar and $^{85}$Kr normalizations and between the PMT and fiducial-volume nuisance parameters.

The ionization response and the atomic treatment of the signal are held fixed in the fit, and their influence is quantified by refitting with modified templates.  
A uniform $\pm10\%$ change of the ER charge yield $Q_y^{\rm ER}$ in Eq.~(\ref{eq:ds50-er-response}), applied to the neutrino templates alone, changes the $H_{\rm ER}$ limit by $+7\%$/$-9\%$, whereas a $\pm10\%$ change of $\sigma_{N_e}$ changes it by $0.2\%$.  
In the analysis region, 13\% of the accepted MM-ER yield originates from $T_e<248~\mathrm{eV}_{ee}$, where the stepping approximation of Eq.~(\ref{eq:zeff}) gives $Z_{\rm eff}\leq8$, 39\% from $T_e<1~\mathrm{keV}_{ee}$, and 61\% from below the K
edge.  
Replacing the stepping approximation by the free-electron limit $Z_{\rm eff}=18$ would increase the accepted MM-ER yield by 23\% and strengthen the limit by 39\%.  
The limit changes by more than the 10\% that a uniform rescaling of the yield would give, $\mu_{\rm lim}\propto N_{\rm MM}^{-1/2}$, because the added yield is concentrated at $N_e<14$, below the L-shell edges, where the background is lowest: the yield more than doubles for $4\leq N_e<10$ and is unchanged above the K edge.  
The expected limit strengthens by 32\%, and the remainder reflects a smaller fitted excess ($\widehat\mu_{\rm eff}=0.58\times10^{-10}\,\mu_B$, $q_0=0.15$).  
The quoted limit therefore does not rely on the magnetic ionization of the inner shells below their binding energies, and the stepping approximation is conservative with respect to the free-electron limit.

It is not necessarily conservative with respect to a complete atomic calculation.  
For independent electrons in hydrogen-like states the exact cross section lies below the step by at most 4\%, at the ionization threshold \cite{Kouzakov2011}.  
With electron correlations, the ab initio atomic factor relative to the stepping approximation is about 0.5 at the ionization threshold of helium and departs from unity by more than 10\% only below about four times the ionization energy \cite{Kouzakov2014}; in germanium the suppression reaches a factor of 0.5 in the sub-keV region, and the stepping approximation is recovered above about $1~\mathrm{keV}$ \cite{Chen2014,Kouzakov2014}; in xenon the ab initio magnetic cross section is not systematically below the stepping approximation \cite{Hsieh2019}.  
A correction for argon is therefore expected to reduce the signal, mainly within a few binding energies of the M- and L-shell thresholds, that is, below about $1~\mathrm{keV}_{ee}$.  
As bracketing tests we apply the germanium suppression to argon: a factor of 0.5 for all $T_e<1~\mathrm{keV}_{ee}$ weakens the limit by 31\% and the expected limit by 53\%, and a factor rising linearly in $\ln T_e$ from 0.5 at $0.1~\mathrm{keV}_{ee}$ to unity at $1~\mathrm{keV}_{ee}$ weakens them by 38\% and 31\%; a 10\% suppression below $1~\mathrm{keV}_{ee}$ weakens the limit by 5\%.  
An ab initio calculation of the argon response is needed to replace these brackets.

\subsubsection{Relation to existing searches}
\label{sec:comparison}

\begin{figure*}[!t]
\centering
\panel{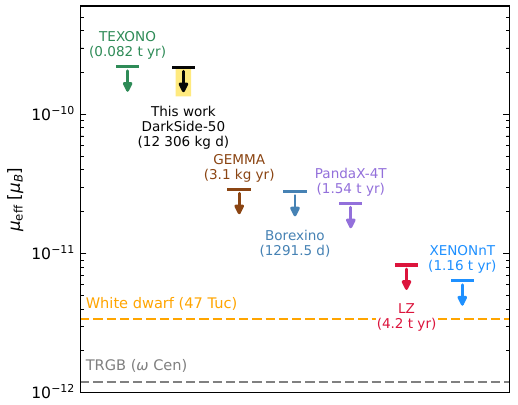}{(a) $H_{\rm ER}$}\hfill
\panel{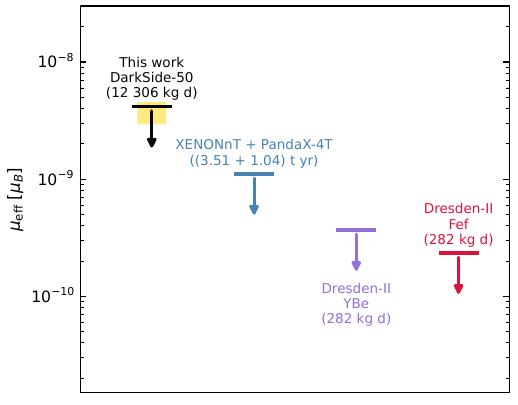}{(b) $H_{\rm NR}$}
\caption{Comparison of the DarkSide-50 restricted-hypothesis limits with existing constraints. 
(a): the $H_{\rm ER}$ limit and the TEXONO, GEMMA, Borexino, PandaX-4T, LZ, XENONnT, white-dwarf, and red-giant constraints \cite{TEXONO,GEMMA,Borexino,LXe3,LZ2026,LXe1,sensitivity_astro1,sensitivity_astro2}.
The stellar comparisons use the hot-white-dwarf luminosity function in 47~Tucanae and the red-giant-branch tip in $\omega$~Centauri, with limits of $3.4\times10^{-12}\,\mu_B$ and $1.2\times10^{-12}\,\mu_B$, respectively, both quoted at 95\% C.L.
(b): the $H_{\rm NR}$ limit, the nuclear-template constraint derived from the XENONnT and PandaX-4T solar-CE$\nu$NS data \cite{DeRomeri2025}, and the Dresden-II CE$\nu$NS-only bounds \cite{enhance1}.  
The shaded bands are the central 68\% intervals of the expected DarkSide-50 limits from the background-only toy Monte Carlo.
Confidence constructions are not matched across the displayed results. The MM-NR contribution is set to zero under $H_{\rm ER}$, and the MM-ER contribution is set to zero under $H_{\rm NR}$.}
\label{fig:experiment-comparison}
\end{figure*}

Figure~\ref{fig:experiment-comparison}(a) compares the DarkSide-50 $H_{\rm ER}$ limit with laboratory and astrophysical constraints. 
PandaX-4T, XENONnT, and the $4.2~\mathrm{t\,yr}$ LZ analysis give 90\% C.L. limits of $2.3\times10^{-11}$, $6.4\times10^{-12}$, and $8.3\times10^{-12}\,\mu_B$ \cite{LXe3,LXe1,LZ2026}; Borexino gives $2.8\times10^{-11}\,\mu_B$ \cite{Borexino}, and the reactor experiments GEMMA and TEXONO give $2.9\times10^{-11}$ and $2.2\times10^{-10}\,\mu_B$
\cite{GEMMA,TEXONO}.  
The DarkSide-50 limit is numerically higher than the xenon results by factors of 9.5--34; throughout this section such factors
compare numerical scales only, because the confidence constructions of the different analyses are not matched.  
The difference reflects the exposure, 34--125 times smaller than those of the xenon searches ($12\,306~\mathrm{kg\,d}$, i.e.\ $0.034~\mathrm{t\,yr}$, against 1.16--4.2~$\mathrm{t\,yr}$), and the $^{39}$Ar, $^{85}$Kr, and detector backgrounds in the few-electron region, which exceed the solar-neutrino rate by more than four orders of magnitude.  
The ER-template result is therefore a liquid-argon demonstration rather than a limit competitive with the xenon results; its value lies in establishing the argon ionization channel as a magnetic-moment probe and in the scaling behavior quantified below.  
The stellar constraints, $3.4\times10^{-12}\,\mu_B$ from the hot-white-dwarf luminosity function in 47~Tucanae and $1.2\times10^{-12}\,\mu_B$ from the tip of the red-giant branch in $\omega$~Centauri (both 95\% C.L.) \cite{sensitivity_astro1,sensitivity_astro2}, depend on stellar-evolution models and are shown separately from the laboratory limits.

Figure~\ref{fig:experiment-comparison}(b) compares the DarkSide-50 $H_{\rm NR}$ limit with CE$\nu$NS-based nuclear-template constraints; these restricted-template comparisons do not imply that the experiments measured independent ER and NR magnetic moments.  
The $1.1\times10^{-9}\,\mu_B$ flavor-universal bound is a phenomenological extraction from the public XENONnT and PandaX-4T solar-$^8$B CE$\nu$NS data \cite{XENONnTCEvNS2024,PandaXCEvNS2024,DeRomeri2025}, dominated by the XENONnT sample; the DarkSide-50 NR-template limit is higher by a factor of 3.8 with an exposure smaller by two orders of magnitude.  
The Dresden-II CE$\nu$NS-only analysis gives $\mu_{\bar\nu_e}<2.34\times10^{-10}$ and $3.68\times10^{-10}\,\mu_B$ (90\% C.L.) for its two quenching models \cite{enhance1}; its reach relies on a reactor flux nearly seven orders of magnitude larger than the solar $^8$B flux relevant here \cite{enhance1,SolarModel2}, and it constrains a short-baseline electron-antineutrino moment rather than the flavor-universal moment of propagated solar neutrinos assumed here.  
The argon CE$\nu$NS data of COHERENT bound $\mu_{\nu_e}$ and $\mu_{\nu_\mu}$ at $(5\text{--}9)\times10^{-9}\,\mu_B$ for pion-decay-at-rest neutrinos \cite{Miranda2020,Cadeddu2020}, the same scale as the DarkSide-50 NR-template limit.  
Differences in source, flavor, target, response, and interval construction therefore preclude a like-for-like ranking of detector technologies.

\subsubsection{Threshold, exposure, and background}

Table~\ref{tab:ds50-threshold} quantifies the expected threshold dependence at the measured exposure and nominal background. 
Raising the threshold from $N_e=4$ to $N_e=20$ changes the expected ER-template limit from $1.76\times10^{-10}\,\mu_B$ to $2.90\times10^{-10}\,\mu_B$, a weakening of about 65\%. 
The NR-template limit changes from $3.86\times10^{-9}\,\mu_B$ to $1.38\times10^{-8}\,\mu_B$, a degradation by a factor of 3.6.  
The observed limits of Eq.~(\ref{eq:ds50-limits}) are weaker than these expected values because of the positive best-fit signal strengths.

\begin{table}[htbp]
\caption{DarkSide-50 expected (background-plus-SM Asimov) 90\% C.L. upper limits for the two restricted templates versus threshold at the measured exposure and nominal background.  
ER entries are in units of $10^{-10}\,\mu_B$ and NR entries in units of $10^{-9}\,\mu_B$.}
\label{tab:ds50-threshold}
\begin{ruledtabular}
\begin{tabular}{lcccc}
Restricted template & $N_e=4$ & $N_e=6$ & $N_e=10$ & $N_e=20$\\
\colrule
ER & 1.76 & 1.98 & 2.15 & 2.90\\
NR & 3.86 & 4.76 & 6.67 & 13.8\\
\end{tabular}
\end{ruledtabular}
\end{table}

\begin{figure*}[!t]
\centering
\panel{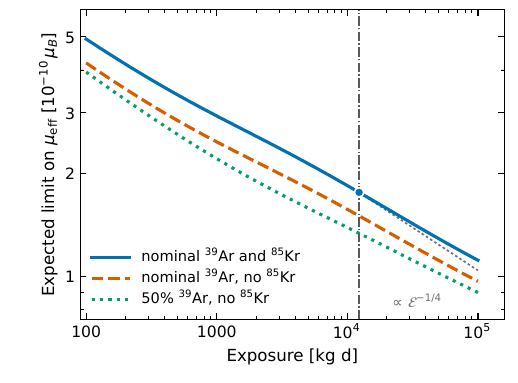}{(a) $H_{\rm ER}$, exposure}\hfill
\panel{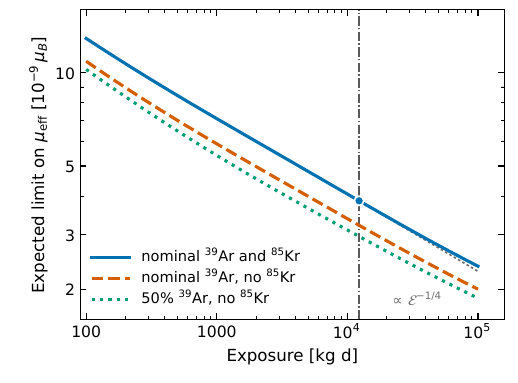}{(b) $H_{\rm NR}$, exposure}\\[1.5ex]
\panel{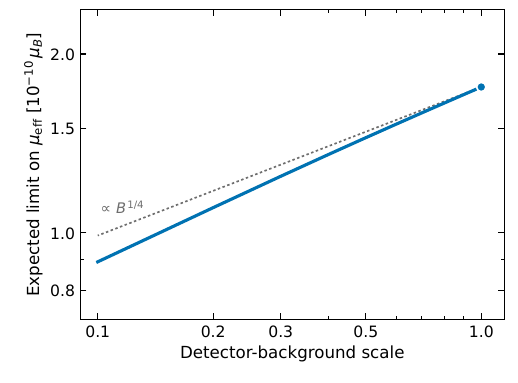}{(c) $H_{\rm ER}$, detector background}\hfill
\panel{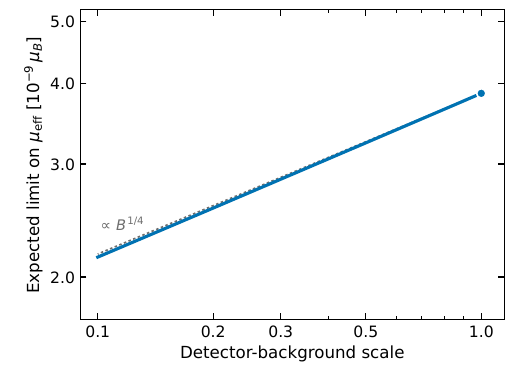}{(d) $H_{\rm NR}$, detector background}
\caption{DarkSide-50 expected (background-plus-SM Asimov) 90\% C.L. upper limits on $\mu_{\rm eff}$ on logarithmic axes.  
(a), (b): dependence on exposure for the $^{39}$Ar and $^{85}$Kr scenarios in the legends; the vertical line and the filled circle mark the measured exposure of $12\,306~\mathrm{kg\,d}$ and the nominal expectation there.  
Power-law fits to the nominal scenario above the measured exposure give $\mu_{\rm lim}\propto{\cal E}^{-0.22}$ ($H_{\rm ER}$) and ${\cal E}^{-0.23}$ ($H_{\rm NR}$).  
(c), (d): dependence on a common scale $B$ applied to the $^{39}$Ar, $^{85}$Kr, PMT, and cryostat backgrounds at the measured exposure; power-law fits give $\mu_{\rm lim}\propto B^{0.29}$ ($H_{\rm ER}$) and $B^{0.25}$ ($H_{\rm NR}$).  Thin dotted lines show the $(B/{\cal E})^{1/4}$ scaling of Eq.~(\ref{eq:sensitivity-scaling}) anchored at the nominal point.  
All panels use $4\leq N_e<170$ and the $q=2.71$ profile-likelihood convention.}
\label{fig:ds50-scans}
\end{figure*}

Figures~\ref{fig:ds50-scans}(a) and \ref{fig:ds50-scans}(b) show the expected limits versus exposure for the nominal background model and for
two reduced-background scenarios.  
At the measured exposure, removing the $^{85}$Kr component changes the expected ER and NR limits from $1.76\times10^{-10}\,\mu_B$ and $3.86\times10^{-9}\,\mu_B$ to $1.50\times10^{-10}\,\mu_B$ and $3.22\times10^{-9}\,\mu_B$, and additionally halving the $^{39}$Ar rate gives $1.34\times10^{-10}\,\mu_B$ and $2.96\times10^{-9}\,\mu_B$.
The background scans in Figs.~\ref{fig:ds50-scans}(c) and \ref{fig:ds50-scans}(d) show that, at the measured exposure, reducing all experimental backgrounds to 10\% of their nominal levels improves the expected ER and NR limits from $1.76\times10^{-10}\,\mu_B$ and $3.86\times10^{-9}\,\mu_B$ to $8.9\times10^{-11}\,\mu_B$ and $2.15\times10^{-9}\,\mu_B$, respectively.
These results show the same hierarchy: retaining a low threshold is especially important for the NR template, while both restricted hypotheses benefit from background control.

The relatively slow improvement with exposure follows from the quadratic dependence of the magnetic-scattering rate on $\mu_{\rm eff}$. 
In a simple background-dominated counting limit, equating the magnetic signal with a background fluctuation gives
\begin{equation}
\mu_{\rm lim}\propto\left(\frac{B}{{\cal E}}\right)^{1/4},
\label{eq:sensitivity-scaling}
\end{equation}
where $B$ is the background rate and ${\cal E}$ is the exposure. 
A background-free sample would instead approach ${\cal E}^{-1/2}$ scaling.
Although the full fits also depend on spectral shape and nuisance correlations, the scans of Fig.~\ref{fig:ds50-scans} follow this law closely: power-law fits to the expected limit give exponents of $-0.22$ ($H_{\rm ER}$) and $-0.23$ ($H_{\rm NR}$) in exposure above the measured value, and $0.29$ ($H_{\rm ER}$) and $0.25$ ($H_{\rm NR}$) in the common background scale.  
A tenfold increase in exposure at the DarkSide-50 background level would therefore improve the ER-template limit by only a factor of about 1.7, which is why increasing the exposure alone does not compensate for the few-electron background, and why background reduction enters on an equal footing with exposure in the DarkSide-LowMass benchmark.
Raising the threshold removes the most enhanced part of the $1/T$ magnetic spectrum, producing the stronger degradation of the NR-template reach.

Taken together, the DarkSide-50 threshold, exposure, and background trends provide a detector-level baseline for the DarkSide-LowMass benchmark, which combines a larger exposure with lower radioactive backgrounds and a two-electron analysis threshold.

\subsection{DarkSide-LowMass expectations}

\begin{figure*}[!t]
\centering
\panel{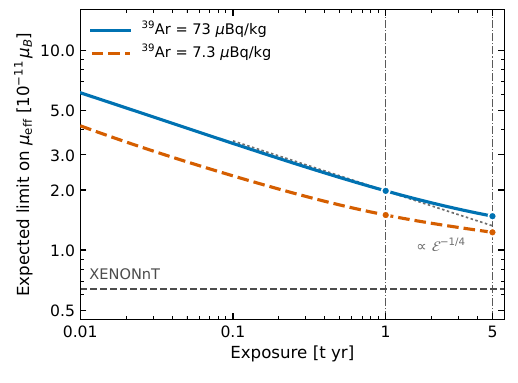}{(a) $H_{\rm ER}$}\hfill
\panel{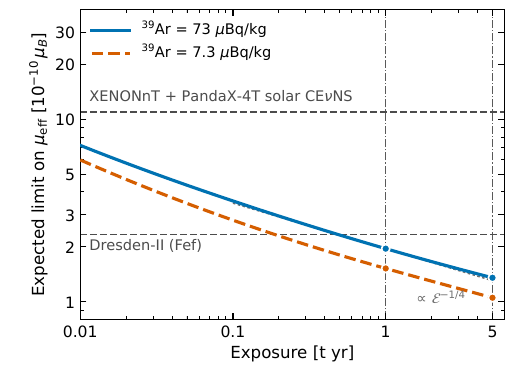}{(b) $H_{\rm NR}$}
\caption{DarkSide-LowMass expected 90\% C.L. upper limits on $\mu_{\rm eff}$ versus exposure for $H_{\rm ER}$ (a) and $H_{\rm NR}$ (b), evaluated at a two-electron threshold for the two $^{39}$Ar benchmarks.  
Filled circles and vertical lines mark the $1$ and $5~\mathrm{t\,yr}$ benchmarks of Table~\ref{tab:dslm-benchmarks}; the thin dotted line shows the ${\cal E}^{-1/4}$ scaling anchored at $1~\mathrm{t\,yr}$.  
Horizontal dashed lines show published values quoted in the text: the XENONnT 90\% C.L. limit \cite{LXe1} in (a), and the nuclear-template bound from XENONnT and PandaX-4T solar CE$\nu$NS data \cite{DeRomeri2025} and the Dresden-II CE$\nu$NS-only bound for the Fef quenching model \cite{enhance1} in (b).  
Unit efficiency and no spurious-electron component are assumed.}
\label{fig:dslm-exposure}
\end{figure*}

The DarkSide-LowMass results are expected limits derived from background-plus-SM Asimov datasets under the assumptions of Sec.~\ref{sec:analysis}. Table~\ref{tab:dslm-benchmarks} summarizes the two restricted-template benchmarks at a two-electron threshold, and Fig.~\ref{fig:dslm-exposure} shows the exposure dependence.

\begin{table}[htbp]
\caption{DarkSide-LowMass expected 90\% C.L. upper limits for the two restricted templates at a two-electron threshold.  
ER entries are in units of $10^{-11}\,\mu_B$ and NR entries in units of $10^{-10}\,\mu_B$.}
\label{tab:dslm-benchmarks}
\begin{ruledtabular}
\begin{tabular}{cccc}
Exposure [$\mathrm{t\,yr}$] & $^{39}$Ar [$\mu\mathrm{Bq/kg}$] &
$H_{\rm ER}$ & $H_{\rm NR}$ \\
\colrule
1 & 73  & 1.98 & 1.96 \\
1 & 7.3 & 1.50 & 1.52 \\
5 & 73  & 1.48 & 1.35 \\
5 & 7.3 & 1.23 & 1.05 \\
\end{tabular}
\end{ruledtabular}
\end{table}

In $2\leq N_e<50$, the weak-ER and CE$\nu$NS rates are 10.2 and 198 $\mathrm{events/(t\,yr)}$. At $10^{-11}\,\mu_B$, the accepted MM-ER and MM-NR rates are 45.5 and 0.087 $\mathrm{events/(t\,yr)}$, so
\begin{equation}
\frac{R_{\rm MM,NR}}{R_{\rm MM,ER}}=1.9\times10^{-3}.
\label{eq:dslm-mm-yield-ratio}
\end{equation}
The corresponding experimental-background rates are approximately $1.61\times10^4$ and $3.19\times10^3~\mathrm{events/(t\,yr)}$ for $^{39}$Ar activities of 73 and $7.3~\mu\mathrm{Bq/kg}$, respectively. 
The ER reach depends on the spectral separation between the MM-ER template and the radioactive background. Under $H_{\rm NR}$, a much larger moment is required for the MM-NR template to affect the fit appreciably, but this template benefits more directly from retaining the first few charge bins.

For ER, the low-$^{39}$Ar expected limits at $1~\mathrm{t\,yr}$ and $5~\mathrm{t\,yr}$ are $1.50\times10^{-11}\,\mu_B$ and $1.23\times10^{-11}\,\mu_B$, respectively.
These values are numerically higher than the published LZ limit by factors of 1.8 and 1.5 and higher than the published XENONnT limit by factors of 2.3 and 1.9 \cite{LZ2026,LXe1}. 
For the $73~\mu\mathrm{Bq/kg}$ benchmark, the corresponding factors are 2.4 and 1.8 relative to LZ and 3.1 and 2.3 relative to XENONnT.
The projected improvement of more than an order of magnitude relative to DarkSide-50 reflects the combined effects of the larger exposure, the lower analysis threshold, the removal of $^{85}$Kr, and the reduced $^{39}$Ar activity; it remains conditional on the projected response and background assumptions, and it shows that a tonne-scale argon detector with the assumed background reaches the same scale as the xenon searches at comparable exposures.

The NR-template projection is where the argon target differs most from xenon. 
The XENONnT and LZ CE$\nu$NS samples establish that multi-tonne xenon experiments can measure solar-neutrino nuclear recoils \cite{XENONnTCEvNS2024,LZCEvNS2026}, and the nuclear-template constraint extracted from these data is $1.1\times10^{-9}\,\mu_B$ \cite{DeRomeri2025}.  
Relative to this benchmark, the low-$^{39}$Ar NR-template limits are numerically lower by factors of about 7 at $1~\mathrm{t\,yr}$ and 10 at $5~\mathrm{t\,yr}$, and they are also below the Dresden-II CE$\nu$NS-only bounds \cite{enhance1}, which benefit from a reactor flux seven orders of magnitude larger.  
This ordering follows from the two-electron threshold and the less compressed recoil spectrum of the lighter nucleus [Eq.~(\ref{eq:tmax})], which partly offset the smaller $Z^2$ factor of argon; it depends on the source, exposure, backgrounds, response, and statistical construction.
Table~\ref{tab:dslm-threshold} makes the response dependence explicit: raising the threshold from $N_e=2$ to $N_e=3$ alone weakens the low-$^{39}$Ar NR-template limit at $5~\mathrm{t\,yr}$ from $1.05\times10^{-10}\,\mu_B$ to $2.40\times10^{-10}\,\mu_B$, because the accepted MM-NR yield is concentrated in the lowest bin, whereas the ER-template limit changes by only 1\%.  
Reducing the $^{39}$Ar activity benefits the ER template more, while preserving the lowest threshold is decisive for the NR template.

\begin{table}[htbp]
\caption{DarkSide-LowMass expected 90\% C.L. upper limits for the two restricted templates versus threshold for the extended $5~\mathrm{t\,yr}$ exposure.
The $^{39}$Ar activities are in $\mu\mathrm{Bq/kg}$; ER entries are in units of $10^{-11}\,\mu_B$ and NR entries are in units of $10^{-10}\,\mu_B$.}
\label{tab:dslm-threshold}
\begin{ruledtabular}
\begin{tabular}{lcccc}
$H$, $^{39}$Ar & $N_e=2$ & $N_e=3$ & $N_e=4$ & $N_e=6$\\
\colrule
$H_{\rm ER}$, 73 & 1.48 & 1.53 & 1.68 & 1.87\\
$H_{\rm ER}$, 7.3 & 1.23 & 1.24 & 1.32 & 1.40\\
$H_{\rm NR}$, 73 & 1.35 & 3.02 & 3.94 & 4.83\\
$H_{\rm NR}$, 7.3 & 1.05 & 2.40 & 3.24 & 3.87\\
\end{tabular}
\end{ruledtabular}
\end{table}

The projection assumes unit efficiency in $2\leq N_e<50$, the discrete response model of Sec.~\ref{sec:analysis}, complete $^{85}$Kr removal, and the digitized background and CE$\nu$NS spectra of the DarkSide-LowMass study \cite{GlobalArgonDarkMatter:2022ppc}. 
Spurious-electron backgrounds and charge-yield, gain, acceptance, and shape uncertainties are not propagated.
In particular, the templates predate the updated DarkSide ionization-response model, which combines ReD, DarkSide-50, ARIS, and SCENE
data to constrain the low-energy NR charge yield \cite{DarkSideIonization2026}.  
A detector-ready analysis therefore requires a measured trigger-and-selection acceptance for 2--4-electron events, explicit spurious- and delayed-electron background models, an argon-specific atomic response for magnetic ionization, and this NR ionization model with propagated uncertainties; because the NR reach is driven by the first electron bin above threshold, its absolute value remains conditional until these inputs are folded into the likelihood.

\section{Conclusion}

We have used the DarkSide-50 S2-only spectrum to constrain neutrino magnetic moments with a liquid-argon ionization detector for the first time, at an electron-recoil threshold of about $0.06~\mathrm{keV}_{ee}$. 
Two restricted-template hypotheses give 90\% C.L. upper limits of $2.18\times10^{-10}\,\mu_B$ ($H_{\rm ER}$) and $4.15\times10^{-9}\,\mu_B$ ($H_{\rm NR}$); the data are consistent with no magnetic signal, the coverage of the construction was verified with toy Monte Carlo, and alternative constructions, linear tilts of the background templates, and a 10\% change of the signal charge yield change the ER limit by 10\% or less.  
These limits hold for the published background shapes and the stepping approximation: profiling approximate exchange, screening, and ionization-response shape uncertainties weakens the ER limit by 27\%, to $2.78\times10^{-10}\,\mu_B$, and a near-threshold suppression of the atomic response as large as that computed for germanium would weaken it by 31\%--38\%.  
Because the accepted MM-NR/MM-ER yield ratio is $4\times10^{-4}$, the ER result is the constraint on $\mu_{\rm eff}$, while the NR result characterizes the sensitivity of the few-electron ionization channel to a nuclear-recoil template.  
The ER limit is higher than the published xenon limits by factors of 26--34 with an exposure smaller by factors of 34--125, and the NR limit is 3.8 times higher than the nuclear-template constraint inferred from the published xenon solar-CE$\nu$NS samples with an exposure smaller by two orders of magnitude; these comparisons establish the scale of the liquid-argon results without equating sources, targets, or confidence constructions.

The same likelihood quantifies what limits the reach.  The expected limit follows the $(B/{\cal E})^{1/4}$ scaling of a background-dominated search for a signal quadratic in the parameter of interest, with fitted exponents of $-0.22$ in exposure and $0.29$ in background for the ER template, so that background reduction enters on an equal footing with exposure; raising the threshold from four to twenty electrons weakens the expected ER-template limit by 65\% and the NR-template limit by a factor of 3.6.  
For the low-$^{39}$Ar DarkSide-LowMass benchmark, the expected ER (NR) limits are approximately $1.5\times10^{-11}\,\mu_B$ ($1.5\times10^{-10}\,\mu_B$) at $1~\mathrm{t\,yr}$ and $1.2\times10^{-11}\,\mu_B$ ($1.1\times10^{-10}\,\mu_B$) at $5~\mathrm{t\,yr}$: within a factor of 1.5--2.3 of the current xenon ER limits, and below the nuclear-template constraints from solar CE$\nu$NS data and from Dresden-II.  
Their different dependencies on threshold and background distinguish the main experimental requirements, radioactive-background control for the ER channel and a validated few-electron ionization response for the NR channel, whose projected limit changes by a factor of 2.3 between two- and three-electron thresholds.  
Realistic efficiency and spurious-electron models, and the updated ionization response with propagated uncertainties, are still required before these benchmarks can be regarded as robust projected sensitivities.

\begin{acknowledgments}
This work is supported by the National Natural Science Foundation of China, Grant No.~W2543015, and the National Key Research and Development Project of China, Grant No.~2022YFA1602001.
\end{acknowledgments}


\bibliography{main}

\end{document}